\documentclass[amsmath,amssymb,twocolumn,superscriptaddress]{revtex4-2}
\usepackage{CJK}
\usepackage{bm}

\usepackage{amsmath,amssymb}
\usepackage[usenames,dvipsnames]{color}
\usepackage{multirow}
\usepackage{stmaryrd}

\usepackage{graphicx}
\usepackage{relsize}
\usepackage{braket}

\usepackage{float}
\usepackage[unicode=true,colorlinks=true,urlcolor=blue,citecolor=blue]{hyperref}
\usepackage[normalem]{ulem}

\definecolor{CandidateColor}{rgb}{0.65,0.32,0.05}

\begin{document}
\begin{CJK*}{UTF8}{gbsn}
    \title{Symmetry Theory of Floquet Unconventional Magnets}

    \author{Jiayu David Cao (曹嘉宇)}
    \affiliation{Department of Physics, University at Buffalo, State University of New York, Buffalo, New York 14260, USA}

    \author{Yuntian Liu (刘云天)}
    \email{yliu369@buffalo.edu}
    \affiliation{Department of Physics, University at Buffalo, State University of New York, Buffalo, New York 14260, USA}

    \author{Igor \v{Z}uti\'{c}}
    \affiliation{Department of Physics, University at Buffalo, State University of New York, Buffalo, New York 14260, USA}
    \begin{abstract}
        Unconventional magnets support diverse transport and magnetoelectric phenomena governed by the symmetry constraints of spin space groups (SSGs).
        Floquet engineering offers a route to fundamentally modifying these constraints, enabling physical phenomena inaccessible in equilibrium.
        Here, we establish a systematic SSG framework for symmetry breaking induced by circularly polarized light (CPL), revealing SSG structures distinct from those of equilibrium magnets.
        We classify CPL-driven collinear antiferromagnets into four symmetry classes and establish the resulting constraints on spin-momentum locking and the anomalous Hall effect.
        Helicity-controlled valley splitting and valley-selective reconstruction of spin-resolved Fermi surfaces in an $i$-wave altermagnet enables optical manipulation of the valley degree of freedom.
        We further uncover a distinctive form of magnetoelectric coupling in which the electric polarization reverses with the N\'eel vector, establishing a one-to-one correspondence between electric polarization and antiferromagnetic order.
        These symmetry-based predictions are supportedby model Hamiltonian calculations.
        Our findings establish Floquet engineering as a promising route to realizing a new class of unconventional magnets, opening avenues for exploring symmetry-enabled phenomena beyond equilibrium systems.
    \end{abstract}

    \maketitle
\end{CJK*}

Unconventional magnets have attracted increasing attention due to their combination of antiferromagnetic order and novel ferromagnetic-like phenomena~\cite{Liu2025:NP,Chen2026:X-UM}, applications in spintronics~\cite{Zutic2004:RMP,Takeuchi2025:S,Baltz2018:RMP}, anomalous transport~\cite{Nakatsuji2015:N,Shao2020:PRL,Smejkal2022:NRM,Chen2022:PRL,Takagi2023:NP}, and unconventional magnons~\cite{Chen2025:N}.
A prominent example is altermagnets~\cite{Smejkal2022:PRX,Mazin2022:PRX,Krempasky2024:N,Denisov2024:PRBL,Zhou2025:N,Lin2025:PRL,Chen2025:PRL,Zhu2025:X-SFETs,Antonenko2025:PRL,Turan2025:PRB,Sheoran2025:PRB,Jungwirth2026:N,Bittencourt2026:PRL,Schrade2026:SA,Daghofer2026:PRL,Osin2026:npjQM,Song2025:NM}, which feature compensated collinear magnetic order in real space while momentum-space spin splitting in the absence of spin--orbit coupling (SOC)~\cite{Hayami2019:JPSJ,Hayami2020:PRB,Yuan2020:PRB,Yuan2021:PRM,Mazin2021:PNAS}.
The distinctive magnetic structure of these materials also enables the manipulation of a range of additional functionalities, including piezomagnetism~\cite{Ma2021:NC,Sheoran2026:PRB,Khodas2026:PRB,Bell2026:PRB}, ferroelectric switching~\cite{Sun2024:NL,Duan2025:PRL,Gu2025:PRL,Zhu2025:PRL,Zhu2025:NL,Zhu2025:SCP,Song2025:N,Gamage2026:X-SSR}, proximity effects~\cite{Zhu2026:PRL1,Fu2026:PRL,Li2026:NM,Vakili2026:PRB,Wong2026:X}, and controllable exciton states~\cite{Cao2025:PRL,Vila2025:PRB,Sun2025:PRB,Wang2026:PRB}.

\begin{figure}
    \centering
    \includegraphics[width=1\linewidth]{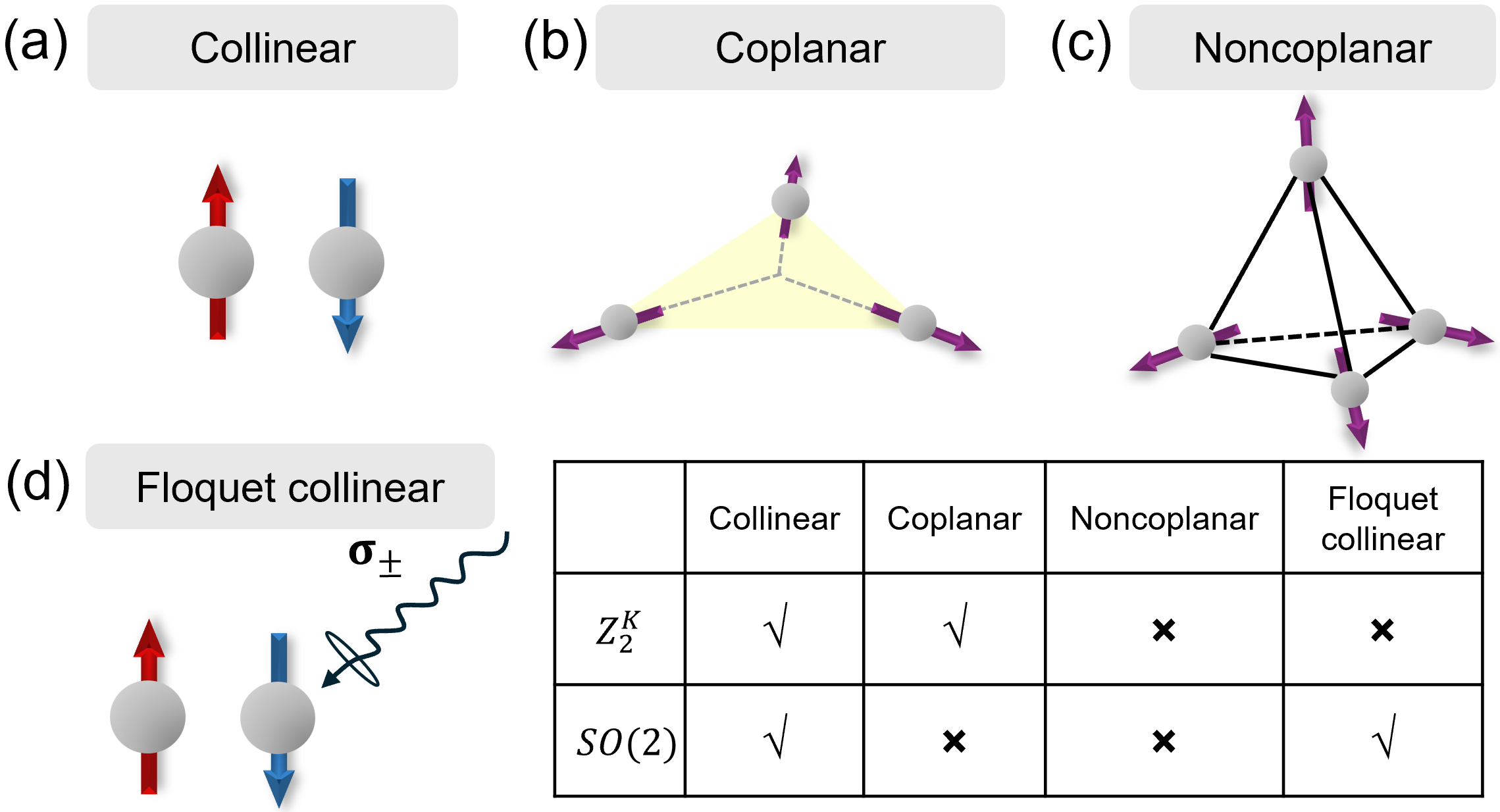}
    \caption{Magnetic systems and their corresponding spin-only groups.
        (a)~Collinear magnet.
        (b)~Coplanar magnet.
        (c)~Noncoplanar magnet.
        (d)~Collinear magnet under circularly polarized light.
        The red (blue) arrows denote local magnetic moments with spin-up (spin-down) character, where spin is a good quantum number.
        The purple arrows denote local magnetic moments for which spin is not a good quantum number.}
    \label{fig:FUM1}
\end{figure}

The recently refined theory of spin space groups (SSGs) ~\cite{Brinkman1966:PRSA,Litvin1974:P,Liu2022:PRX,Chen2024:PRX,Xiao2024:PRX,Jiang2024:PRX,Yang2024:NC,Liu2026:N,Yu2026:NSR} provides an effective framework for describing unconventional magnets and their properties~\cite{Zhu2024:N,Zhu2025:NC,Li2025:X-MO}.
For example, the collinear, coplanar, and noncoplanar characteristics of magnetic structures can be classified by the spin-only group component of their SSGs, corresponding to $Z^K_2\ltimes SO(2)$, $Z^K_2$ and the identity group $E$, respectively [Figs.~\ref{fig:FUM1}(a)-\ref{fig:FUM1}(c)].
Here $Z^K_2=\{E,TU_{\bm{n}}(\pi)\}$, where $TU_{\bm{n}}(\pi)$ denotes the combinated operation of time-reversal symmetry $T$ and $180^{\circ}$ spin-flip operation $U_{\bm{n}}(\pi)$.
These symmetries impose fundamental constraints on the physical properties of unconventional magnets.
For example, the spin-$SO(2)$ symmetry of collinear magnets ensures that spin remains a good quantum number in the absence of SOC, thereby allowing a high degree of spin polarization.
In collinear and coplanar magnets, the $TU_{\bm{n}}(\pi)$ operation preserves an effective time-reversal symmetry in real space.
Consequently, many $T$-odd responses, such as the anomalous Hall effect (AHE), can arise only in the presence of SOC in such systems.

An intriguing question is whether magnetic systems can realize symmetry settings beyond these conventionally consideration.
Floquet engineering provides a controllable route toward this goal by using a time-periodic driving field to create photon-dressed electronic states and reshape the effective Hamiltonian of a material~\cite{Oka2019:ARCM}.
Circularly polarized light (CPL) introduces helicity, thereby breaking $TU_{\bm{n}}(\pi)$ and producing a distinct symmetry setting in collinear magnets, in which the spin-only group is reduced to $SO(2)$ [Fig.~\ref{fig:FUM1}(d)].
This symmetry reduction can transform properties commonly associated with unconventional magnets.
An odd-parity spin splitting can be induced in collinear antiferromagnets (AFMs) through Floquet engineering~\cite{Huang2026:PRL,Zhu2026:PRL,Li2026:PRL,Cardenas2026:X-CA}, while an even parity spin splitting is the hallmark of undriven collinear magnets, including both ferromagnets and altermagnets.
These findings suggest that Floquet unconventional magnets may host additional properties inaccessible in their equilibrium counterparts.
A systematic exploration of such phenomena, combined with an SSG-based analysis, is therefore of considerable interest.

In this work we develop an SSG framework for Floquet magnets.
We first derive the symmetry breaking induced by CPL in the high-frequency effective Hamiltonian.
This analysis identifies four symmetry classes of Floquet collinear AFMs, each imposing distinct symmetry constraints on physical phenomena.
At the electronic-structure level, we demonstrate how these constraints govern CPL-induced modifications of spin--momentum locking and valley splitting, enabling the reconstruction of spin-resolved Fermi surfaces and offering potential control over spin transport.
At the level of macroscopic responses, CPL driving always lifts the symmetry constraints that otherwise prohibit the AHE, allowing an AHE even in the absence of SOC.
We uncover a distinct form of magnetoelectric coupling in which the electric polarization remains parallel to the N\'eel vector, enabling electrical readout of antiferromagnetic order.
The model Hamiltonian calculations further supportsthese symmetry-based predictions.
Together, our findings extend the symmetry framework of magnetic order to Floquet systems, revealing a distinct class of unconventional magnets with properties inaccessible in equilibrium.

\textit{Symmetry analysis} ---
We first revisit the intrinsic symmetries of magnetic systems.
They are dominated by crystal field and magnetic exchange interactions and are described by SSG elements $g=\{g_s||g_l\}$.
Here, $g_s$ denotes a spin-space operation (spin rotations, time-reversal $T$), while $g_l$ is a real-space operation (spatial rotation, space-inversion $P$).
Including SOC locks spin-space rotations to real-space rotations, thereby reducing the SSG symmetry to that described by a magnetic space group (MSG).

We consider normally incident CPL, its electric field rotates in the plane of the two-dimensional (2D) system.
In the long-wavelength limit, the driving field is described by the vector potential $\bm{A}_\eta(t)=A_0(\cos\omega t, \eta\sin\omega t)$, with $A_0$ for the vector-potential amplitude and $\eta=\pm1$ for the $\pm$ helicities.
The time-periodic Hamiltonian $H_\eta(t)$ is obtained from the static Hamiltonian, $H$ by the substitution $\bm{p}\rightarrow\bm{p}+e\bm{A}_\eta(t)$, which accounts for the light--matter coupling, $\bm{p}=-i\hbar\nabla$ is the momentum operator, and $-e$ is the electron charge.
To describe the light-dressed electronic bands and analyze their symmetries, we use a time-independent Floquet effective Hamiltonian.
In the off-resonant, high-frequency limit, it is obtained from the van Vleck expansion~\cite{Oka2019:ARCM}
\begin{equation}
    \label{eq:van-vleck}
    H_{\mathrm{eff}}^{(\eta)} =
    H_{\eta,0} + \sum_{n>0}\frac{[H_{\eta,-n},H_{\eta,n}]}{n\hbar\omega}
    + \mathcal{O}(\omega^{-2}),
\end{equation}
with $H_{\eta,n}=(1/T_0)\int_0^{T_0} H_\eta(t)e^{in\omega t}\,\mathrm{d}t$ as the $n$th Fourier component of $H_\eta(t)$ and $T_0=2\pi/\omega$ the driving period.
The second term in Eq.~(\ref{eq:van-vleck}) captures the symmetry breaking induced by CPL.
We therefore determine the Floquet-induced symmetry breaking by identifying which symmetries $g$ of the static (undriven) $H$ leave $H_{\mathrm{eff}}^{(\eta)}$ invariant
\begin{equation}
    \label{eq:Heff-symmetry}
    gH_{\mathrm{eff}}^{(\eta)}g^{-1}
    =H_{\mathrm{eff}}^{(\eta)}.
\end{equation}
Neither $T$, nor the in-plane twofold rotation $C_{2\parallel}$ satisfies Eq.~(\ref{eq:Heff-symmetry}), whereas their combination $C_{2\parallel}T$ remains a symmetry.
Both operations leave the time-averaged term $H_{\eta,0}$ invariant but reverse the sign of the commutator term in Eq.~(\ref{eq:van-vleck}), so their combination preserves $H_{\mathrm{eff}}^{(\eta)}$.
In contrast, rotations $C_{Nz}$ about the propagation axis and inversion $P$ preserve $H_{\mathrm{eff}}^{(\eta)}$ because their action on the driving field is equivalent to a shift of the time origin.
Since $M_\parallel=PC_{2\parallel}$, the in-plane mirror $M_\parallel$ is broken, whereas $M_\parallel T$ is preserved.
These results are summarized in Table~\ref{tab:floquet-symmetry} derived in the Supplemental Material~\cite{SM}.

\begin{table}[H]
    \caption{Fixed-helicity Floquet symmetry.
        A check $\checkmark$ ($\times$) mark denotes preserved (broken).}
    \label{tab:floquet-symmetry}
    \begin{ruledtabular}
        \resizebox{\columnwidth}{!}{\begin{tabular}{c|ccccccc}
            $g$& $C_{Nz}$ & $P$ & $C_{2\parallel}$ & $M_{\parallel}$
            & $T$ & $C_{2\parallel}T$
            & $M_{\parallel}T$ \\
            \hline
            $H_{\mathrm{eff}}^{(\eta)}$ & $\checkmark$ & $\checkmark$ & $\times$
            & $\times$ & $\times$ & $\checkmark$ & $\checkmark$
        \end{tabular}
        }
    \end{ruledtabular}
\end{table}

Because the commutation relations between all spin rotation operations and $H_{\mathrm{eff}}^{(\eta)}$ are identical to those of the corresponding $H_0$, combining any operation listed in Table~\ref{tab:floquet-symmetry} with an arbitrary spin rotation leaves the results unchanged.
Therefore, time-averaged CPL can break $TU_{\bm{n}}(\pi)$ while preserve $SO(2)$ spin rotation.
These results demonstrate that the SSG breaking induced by CPL is equivalent to that induced by an out-of-plane orbital magnetization in real space.
This type of the controllable symmetry breaking is uncommon and typically occurs only in systems with complex noncoplanar magnetic structures~\cite{Takagi2023:NP,Chen2024:PRX} or under specific correlation-driven mechanisms in twisted flat band systems~\cite{Holtzmann2026:N,Huber2026:N,Chang2026:NC,Zhao2026:PQE}.

\textit{Magnetic classifications} ---
After establishing a comprehensive understanding of the symmetry breaking induced by CPL Floquet engineering, we now systematically classify the possible symmetry groups of the resulting Floquet magnets.
With our focus on the Floquet-induced special SSG structure [Fig.~\ref{fig:FUM1}(d)], we first revisit the general SSG structure of collinear AFMs~\cite{Chen2025:N}
\begin{equation}
    \label{eq:equilibrium-nontrivial-group}
    G=(L\cup\{T\Vert \mathcal{A} \}L) \times Z^K_2\ltimes SO(2),
\end{equation}
where $L$ is the subgroup of $G$ that preserves each spin channel, while $\{T\Vert \mathcal{A}\}$ denotes a representative operation that reverses the spin channels.
Depending on whether $\mathcal{A}$ represents $P$, a lattice translation ($\tau$), or a proper/improper spatial rotation, 3D collinear AFMs can be classified as: $PT$ AFMs, $T\tau$ AFMs, and altermagnets.
In 2D, however, this classification requires an additional distinction.
The operation $\{U_{\bm{n}}(\pi)\Vert M_z\}$ or $\{T\Vert C_{2z}\}$ can enforce spin degeneracy throughout the entire 2D Brillouin zone, thereby excluding systems with $\mathcal{A}=M_z,C_{2z}$ from the altermagnetic classification~\cite{Bai2025:PRL}.

Next, we examine how Floquet CPL modifies these three types of SSGs.
As established above in Table.~\ref{tab:floquet-symmetry}, CPL-induced symmetry breaking affects only the operations involving $T$, $C_{2\parallel}$ and $M_{\parallel}$.
It is therefore sufficient to track the changes in $L$ and in the $T$-combined operations to determine the modification of the overall group structure.
In this way, $L$ can be decomposed into at most two subsets $L=L'\cup\{E\Vert \mathcal{B}\}L'$, where $L'$ is the CPL-preserving subgroup of $L$ and, when present, $\mathcal{B}L'$ is the coset generated by an operation $\mathcal{B}$ broken by CPL.
If $L$ contains neither $C_{2\parallel}$ nor $M_{\parallel}$, $\mathcal{B}$ is absent and $L=L'$.
In this case, Floquet CPL does not break any crystal symmetry within an individual spin channel.

Similarly, the parts involving $\{T\Vert \mathcal{A}\}$ and $TU_{\bm{n}}(\pi)$ can be decomposed into cosets according to whether the corresponding operations are preserved or broken under Floquet CPL.
All the operations broken by CPL are of order two, and the combinations of any two such operations remain preserved under CPL.
Therefore, collinear AFMs under CPL driving retain a group structure of the form $G'=(FL')\ltimes SO(2)$, where $F$ is a subgroup of $G'$ that can take four distinct forms depending on its generators, corresponding to four classes of Floquet collinear AFMs:

\noindent(1) $F$ is generated by $\{U_{\bm{n}}(\pi)\Vert P\}$ and $\{TU_{\bm{n}}(\pi)\Vert \mathcal{B}\}$;

\noindent(2) $F$ is generated by $\{U_{\bm{n}}(\pi)\Vert \tau\}$ and $\{TU_{\bm{n}}(\pi)\Vert \mathcal{B}\tau\}$;

\noindent(3) $F$ is generated by $\{U_{\bm{n}}(\pi)\Vert \mathcal{A}\}$ and $\{TU_{\bm{n}}(\pi)\Vert \mathcal{B}\}$;

\noindent(4) $F$ is generated by $\{T\Vert \mathcal{A}\}$ and $\{TU_{\bm{n}}(\pi)\Vert \mathcal{B}\}$.

Consistent with this discussion, the generator related to $\mathcal{B}$ may be absent in all four classes if $L$ contains neither $C_{2\parallel}$ nor $M_{\parallel}$.
Classes (1) and (2) originate from $PT$ AFMs and $T\tau$ AFMs, while (3) and (4) arise from AFMs in which the two spin channels are related by a proper/improper spatial rotation, and are distinguished by whether $\mathcal{A}$ belongs to the set of symmetry operations preserved under CPL, as listed in Table~\ref{tab:floquet-symmetry}.
In all four classes, the SSG symmetry protects the vanishing spin magnetization under CPL driving, thereby ensuring that the systems remain well-defined collinear AFMs under Floquet engineering~\cite{Liu2026:N}.
By comparing the symmetries of these systems with those of their counterparts before CPL driving, we can systematically identify Floquet-induced changes in their electronic structures and transport responses, thereby revealing universal principles governing Floquet unconventional magnets.

\textit{Spin splitting and valley splitting} ---
Floquet-induced modifications to the Hamiltonian are directly reflected in the electronic band structure.
Floquet driving can induce odd-parity spin splitting in collinear AFMs even in the absence of SOC~\cite{Huang2026:PRL,Zhu2026:PRL,Li2026:PRL}.
In contrast, without Floquet driving, the $TU_{\bm{n}}(\pi)$ symmetry of collinear magnets enforces $E_{\uparrow}(k) = E_{\uparrow}(-k)$, thereby restricting the spin splitting to even parity~\cite{Smejkal2022:PRX}.

Our classification of Floquet collinear AFMs provides a direct understanding of the spin-splitting characteristics of each class, as the symmetry constraint on spin-momentum locking can be inferred from the generators of $F$.
The spin-$SO(2)$ symmetry preserved under Floquet driving ensures that spin remains a good quantum number, maintaining two decoupled spin channels in all four classes in the absence of SOC.
In class (1), the $\{U_{\bm{n}}(\pi)\Vert P\}$ symmetry enforces $E_{\uparrow}(k) = E_{\downarrow}(-k)$, thereby restricting the spin splitting to odd parity.
In class (2), the $\{U_{\bm{n}}(\pi)\Vert \tau\}$ symmetry enforces $E_{\uparrow}(k) = E_{\downarrow}(k)$, preserving spin degeneracy throughout the Brillouin zone.
In class (3), spin degeneracy is likewise preserved throughout the Brillouin zone when $\mathcal{A}=M_z$.
In class (4), the $\{U_{\bm{n}}(\pi)\Vert C_{2z}\}$ symmetry for $\mathcal{A}=C_{2z}$ constrains the spin splitting to odd parity, as in class (1).
For other choices of $\mathcal{A}$ in classes (3) and (4), Floquet driving further reduces the symmetry, modifying the preexisting spin-splitting pattern.
These relationships between the spin-momentum-locking patterns of Floquet collinear AFMs and their equilibrium counterparts provide a practical guideline for identifying candidate materials.

\begin{figure}
    \centering
    \includegraphics[width=1\linewidth]{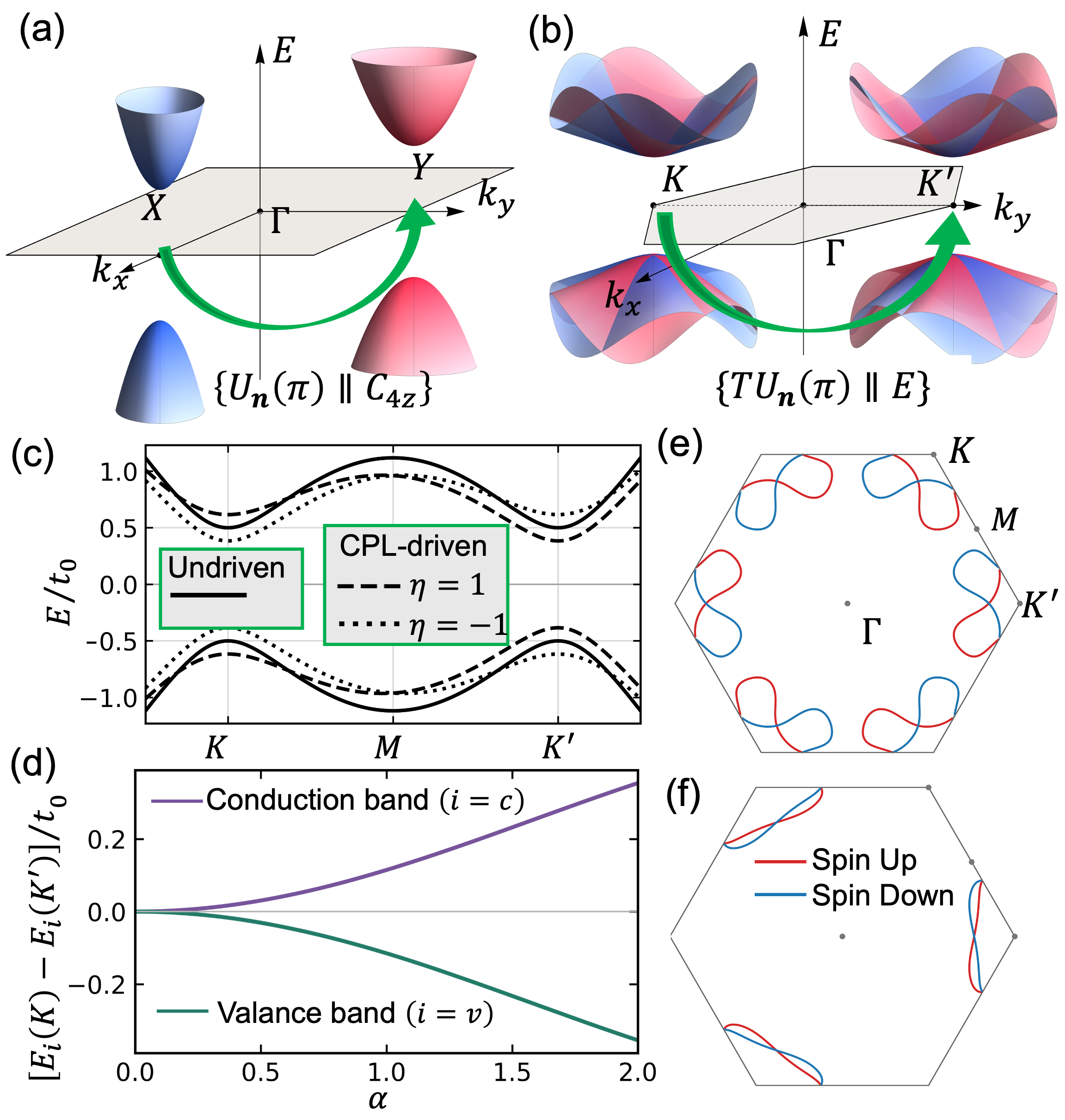}
    \caption{Symmetry and Floquet-induced valley splitting.
        Symmetry-related valleys in (a) $d$-wave and (b) $i$-wave altermagnets, with the connecting SSG operations indicated.
        (c) Undriven (solid) and CPL driven (dashed) $i$-wave band dispersions.
        (d) Conduction- and valence-band (c, v) valley energy differences, $[E_i(K)-E_i(K')]/t_0$ with $i=c,v$, for the driving amplitude $\alpha=eA_0a/\hbar$, $A_0$ is the vector-potential amplitude and $a$ is the lattice constant.
        Spin-resolved Fermi surfaces (e) without and (f) with driving, showing the emergence of an $f$-wave-like pattern through valley selection.
        Red (Blue) curves: spin up (spin down).}
    \label{fig:FUM2}
\end{figure}

In addition to spin-momentum locking, control of the valley degree of freedom is desirable for valley-selective optical manipulation and topological phenomena relevant to valleytronics~\cite{Cao2025:PRL,Sun2025:PRB,Xiao2007:PRL,Zhou2021:PRL,Huang2024:Science}.
The SSG symmetry protecting valley degeneracy determines how the valleys can be selectively controlled in the absence of SOC.
A typical case is tetragonal $d$-wave altermagnets such as $\mathrm{V_2Se_2O}$, the $\{U_{\bm n}(\pi)\Vert C_{4z}\}$ symmetry connects the opposite-spin valleys at $X$ and $Y$ [Fig.~\ref{fig:FUM2}(a)].
By breaking this symmetry, uniaxial strain along $x$ or $y$ removes the valley degeneracy~\cite{Ma2021:NC}.
However, in hexagonal systems, the $TU_{\bm n}(\pi)$ symmetry relates two opposite-momentum valleys at $K$ and $K'$, thus enforcing their energy degeneracy [Fig.~\ref{fig:FUM2}(b)].
In the absence of SOC, this symmetry remains intact under structural modification that preserves collinear magnetic order.
Lifting the valley degeneracy therefore requires breaking $TU_{\bm n}(\pi)$, which can be achieved through CPL-based Floquet engineering.

To illustrate this mechanism, we consider a minimal honeycomb-lattice model of an $i$-wave altermagnet with two inequivalent sublattices, $A$ and $B$, whose onsite energies differ by $\Delta$, each hosting both spin states.
The undriven Hamiltonian is
\begin{equation}
    \label{eq:i-Hk}
    H(\bm{k})=\gamma_{\bm{k}}\sigma_+ +\gamma_{\bm{k}}^*\sigma_- +\frac{\Delta}{2}\sigma_z +h_{\bm{k}}s_z,
\end{equation}
where $\bm{\sigma}$ ($\bm{s}$) are orbital (spin) Pauli matrices, and $\sigma_\pm=(\sigma_x\pm i\sigma_y)/2$.
Here, $\gamma_{\bm{k}}=t_0\sum_{j=1}^3e^{i\bm{k}\cdot\boldsymbol\delta_j}$ and $h_{\bm{k}}=2\lambda_{\mathrm{AM}}\sum_{j=1}^3\sum_{\chi=\pm1}\chi\cos(\bm{k}\cdot\boldsymbol\ell_j^\chi)$ are the spin-independent and spin-dependent hopping, of amplitudes $t_0$, $\lambda_{\mathrm{AM}}$, that induces $i$-wave splitting~\cite{Jasiewicz2026:npjQM}.
The hopping vectors are $\boldsymbol\delta_j=C_{3z}^{j-1}(0,a/\sqrt3)$ and $\boldsymbol\ell_j^\chi=C_{3z}^{j-1}(\chi a/2,-3\sqrt3 a/2)$, where $j=1,2,3$ and $a$ is the lattice constant.
Applying the expansion in Eq.~(\ref{eq:van-vleck}) to Eq.~(\ref{eq:i-Hk}) under CPL and retaining only the $n=1$ term, we obtain
\begin{equation}
    \label{eq:iwave-effective}
    \begin{aligned}
        H_{\mathrm{eff}}^{(\eta)}(\bm{k})
        &\approx H_{\eta,0}(\bm{k})
        +\frac{[H_{\eta,-1}(\bm{k}),H_{\eta,1}(\bm{k})]}{\hbar\omega}\\
        &=H_{\eta,0}(\bm{k})+m_\eta(\bm{k})\sigma_z,
    \end{aligned}
\end{equation}
where $H_{\eta,0}(\bm{k})$ is the time-averaged driven Hamiltonian.
At the valleys, the light-induced term is $m_\eta(K)=-m_\eta(K')=\eta[9t_0^2/(\hbar\omega)]J_1^2(\alpha/\sqrt3)$, with $\alpha=eA_0a/\hbar$ the dimensionless driving amplitude, and $J_1$ the first-order Bessel function.

CPL driving produces an energy splitting between the $K$ and $K'$ valleys that reverses sign with $\eta$, while preserving spin degeneracy at each valley [Figs.~\ref{fig:FUM2}(c),~\ref{fig:FUM2}(d)].
This splitting reshapes the spin-resolved Fermi surfaces when electron doping places the Fermi level between the two conduction-band minima.
Only one valley then contributes to electron pockets.
This valley selection halves the number of intersections between the spin-up and spin-down Fermi contours, yielding an $f$-wave-like pattern [Figs.~\ref{fig:FUM2}(e),~\ref{fig:FUM2}(f)].
Beyond the direct modification of preexisting spin--momentum locking discussed for classes (3) and (4), valley selection provides an additional route to controlling the spin-resolved Fermi-surface pattern.
Floquet driving sets the valley energy splitting, while doping selects the contributing pockets, allowing the nodal pattern of the Fermi contours to change with slightly modifying the underlying $i$-wave spin splitting.

\textit{Phenomenon} ---
Next, we turn to the physical phenomena in Floquet unconventional magnets.
The coexistence of the AHE and negligible net magnetization is a key feature of certain unconventional magnets~\cite{Liu2025:NP}.
In collinear and coplanar magnets, the AHE can arise only in the presence of SOC, due to the constraint imposed by the SSG symmetry $TU_{\bm{n}}(\pi)$.
However, CPL driving breaks $TU_{\bm{n}}(\pi)$, allowing the AHE to emerge without SOC, even in collinear AFMs~\cite{Zhu2026:PRL}.

Our analysis establishes a more general result: The AHE is always symmetry-allowed in CPL-driven systems in the absence of SOC.
This follows from the identical transformation properties of the Hall conductivity $\sigma_{xy}$ and the CPL-induced effective perturbation under the SSG operations, as given in Table~\ref{tab:floquet-symmetry}.
Combined with our previous conclusion, all four classes of CPL-driven collinear AFMs could maintain AHE with SSG-protected negligible spin magnetization.

\begin{figure}
    \centering
    \includegraphics[width=1\linewidth]{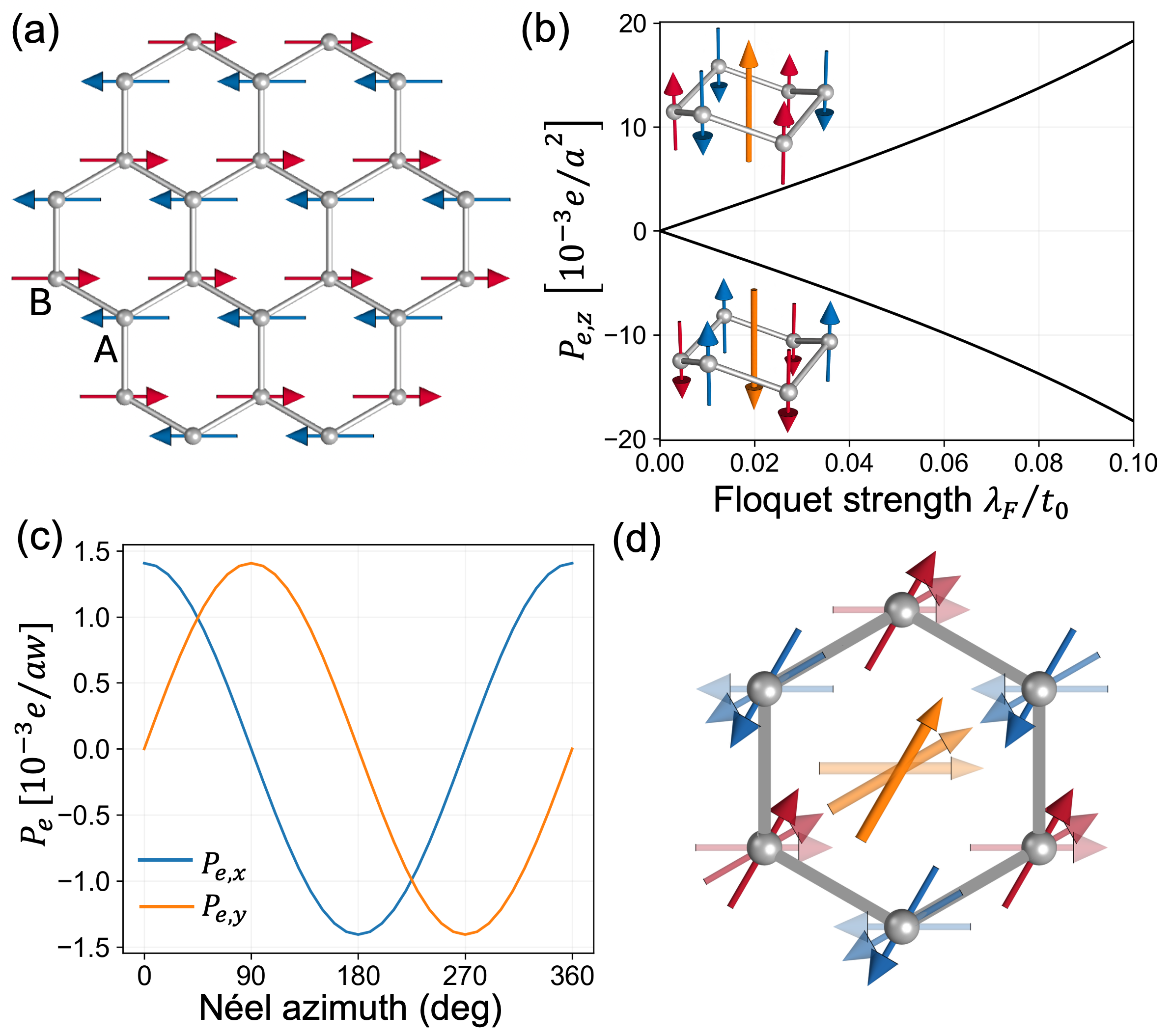}
    \caption{Floquet-induced coupling between N\'eel order and electric polarization $\bm{P}_e$.
        (a) Buckled honeycomb AFM, with sublattices $A$ and $B$ and their opposite spins $\bm{S}_A $, $\bm{S}_B$ (blue, red arrows).
        (b) Out-of-plane $P_{e,z}$ (orange arrows) for opposite N\'eel orientations, $\bm{n}_N=\pm\hat{\bm{z}}\propto(\bm{S}_B-\bm{S}_A)$, versus Floquet hopping strength.
        (c) In-plane $P_{e,x}$ and $P_{e,y}$ versus N\'eel azimuth angle, evaluated relative to the undriven state at each orientation.
        (d) Schematic of coupled N\'eel vector $\bm{P}_e$ rotation; blue, red arrows: denote sublattice spins, orange arrows: $\bm{P}_e$.
        $a$ is the lattice constant and $w$ is the effective layer thickness, defined as the separation between the two orbital centers. }
    \label{fig:FUM3}
\end{figure}

Floquet driving can also modify SOC-dependent responses associated with the spin orientation, such as magnetoelectric coupling that connects magnetic order with electric polarization $\bm{P}_e$~\cite{Dzyaloshinskii1960}.
The electrical control and detection of magnetic order is an important goal~\cite{Wadley2016:Science,Zhou2025:N,Han2024:SA,Kosub2017}.
We show that the interplay of CPL driving and SOC enables a special magnetoelectric coupling (Fig.~\ref{fig:FUM3}) in class (1) Floquet collinear AFMs that maintain $\{U_{\bm{n}}(\pi)\Vert P\}$, where $\bm{P}_e$ is forbidden in the absence of SOC due to its $P$ symmetry.
In contrast to equilibrium $PT$ AFMs, which retain $\{T\Vert P\}$ under SOC, class (1) Floquet collinear AFMs lose $\{U_{\bm{n}}(\pi)\Vert P\}$ under SOC, lifting the symmetry constraint on $\bm{P}_e$ and allowing its coupling to the antiferromagnetic N\'eel vectors $\bm{n}_N=(\bm{S}_B-\bm{S}_A)/|\bm{S}_B-\bm{S}_A|$, the difference between the spins $\bm{S}_A,\bm{S}_B$ of the sublattices $A,B$.

We realize this symmetry setting in a tight-binding model on a buckled honeycomb lattice with SOC and antiferromagnetic order~\cite{Kane2005:PRL-Z2,Moore2007:PRB,Liu2011:PRB,Ezawa2013:PRB}.
The two space inversion-related sublattices, $A$ and $B$, carry antiparallel magnetic moments [Fig.~\ref{fig:FUM3}(a)].
The undriven Hamiltonian is
\begin{equation}
    \label{eq:neel-polarization-undriven}
    \begin{aligned}
        H={}&\Bigl[t_0\sum_{\langle ij\rangle}c_i^\dagger c_j
        +i\lambda_{\mathrm{SO}}\sum_{\langle\!\langle ij\rangle\!\rangle}
        \nu_{ij}c_i^\dagger s_zc_j\\
        &-i\lambda_{\mathrm R}\sum_{\langle\!\langle ij\rangle\!\rangle}
        \mu_i c_i^\dagger(\bm{s}\times\hat{\bm{d}}_{ij})_z c_j
        +\mathrm{H.c.}\Bigr]\\
        &-h\sum_i\mu_i c_i^\dagger(\bm{n}_N\cdot\bm{s})c_i .
    \end{aligned}
\end{equation}
Here $c_i=(c_{i\uparrow},c_{i\downarrow})^T$ and $c_i^\dagger$ are the two-component electron annihilation and creation operators, and $\bm{s}$ denotes the Pauli matrices in spin space.
The sums $\langle ij\rangle$ and $\langle\!\langle ij\rangle\!\rangle$ run over nearest- and next-nearest-neighbor bonds, respectively; H.c. denotes the Hermitian conjugate.
The parameters $t_0$, $\lambda_{\mathrm{SO}}$, $\lambda_{\mathrm R}$, and $h$ denote the nearest-neighbor hopping amplitude, intrinsic SOC strength, Rashba SOC strength, and staggered exchange field strength, respectively.
The sublattice sign is $\mu_{A/B}=\pm1$.
We define $\bm{d}_{ij}=\bm{r}_j-\bm{r}_i$ along the path $i \to j$ and the corresponding unit vector $\hat{\bm{d}}_{ij}=\bm{d}_{ij}/|\bm{d}_{ij}|$.
The chirality factor is $\nu_{ij}=\operatorname{sgn}[(\bm{d}_{ik}\times\bm{d}_{kj})_z]$, where $k$ is the common nearest neighbor along the path $i\to k\to j$.
Floquet driving with CPL generates a spin-independent next-nearest-neighbor hopping, resulting in
\begin{equation}
    \label{eq:neel-polarization-floquet}
    H_{\mathrm{eff}}^{(\eta)}=H+\Bigl[
    i\eta\lambda_{\mathrm F}
    \sum_{\langle\!\langle ij\rangle\!\rangle}
    \nu_{ij}c_i^\dagger c_j+\mathrm{H.c.}\Bigr],
\end{equation}
where, as before, $\eta=\pm1$ labels the light helicity.

We calculate the induced electric polarization as a function of $\bm{n}_N$ orientation, as described in Ref.~\cite{SM}.
For an out-of-plane magnetic easy axis, $\bm{P}_e \|  \bm{n}_N$ and $\bm{P}_e$ reverses upon $\bm{n}_N$ reversal [Fig.~\ref{fig:FUM3}(b)].
Calculations for $\bm{n}_N$ along $+z$ and $-z$ reveal an approximately linear dependence of $\bm{P}_e$ on the Floquet driving strength near zero.
For an in-plane magnetic easy axis, as the $\bm{n}_N$ rotates through (360$^\circ$) in the plane, $\bm{P}_e$ maintains a nearly constant magnitude while remains parallel to $\bm{n}_N$ [Fig.~\ref{fig:FUM3}(c)].

Together, these results reveal a distinct form of magnetoelectric coupling in which $\bm{P}_e \|  \bm{n}_N$ is retained across the considered magnetic configurations [Fig.~\ref{fig:FUM3}(d)].
This behavior is a striking contrast from that of equilibrium systems, where $T$ symmetry requires identical $\bm{P}_e$ for states with opposite N\'eel vectors.
Floquet driving instead enables a N\'eel-vector-odd $\bm{P}_e$ that reverses with the magnetic order, establishing a direct correspondence between $\bm{P}_e$ and $\bm{n}_N$ orientation.
This coupling provides a path for the electrical readout of antiferromagnetic states.

\textit{Outlook}---
The established symmetry-based correspondence allows the identification of candidate Floquet unconventional magnets to benefit from advances in 2D AFMs~\cite{Burch2018:N,Park2026:RMP} multiferroics~\cite{Liang2026:X}, and spin-CPL transduction~\cite{Dainone2024:N}.
Taking the example of the discussed magnetoelectric coupling, the relevant candidate materials belong to class (1), corresponding to $PT$ AFMs.
The layered manganese phosphorus trichalcogenides (MnPX$_3$, X = S, Se) represent promising candidates, as they share the same spin point group $^{\bar1}\bar3^{\bar1}m^{\infty m}1$ with $H$ in Eq.~(\ref{eq:neel-polarization-undriven}) and, therefore, exhibits the same one-to-one correspondence between $\bm{n}_N$ and $\bm{P}_e$.
MnPS$_3$ and MnPSe$_3$ exhibit out-of-plane and in-plane $\bm{n}_N$ in their respective magnetic ground states~\cite{Kurosawa1983:JPSJ,Wiedenmann1981:SSC}, providing versatile material platforms with different easy-axis orientations.

Our symmetry framework provides a foundation for investigating a broader range of physical phenomena in Floquet unconventional magnets.
Beyond transport responses such as the nonlinear Hall effect, it may also guide the exploring of topological phenomena, which have attracted interest in Floquet engineering~\cite{Oka2009:PRB,Lindner2011:NP,Mciver2020:NP} and can be systematically investigated using symmetry indicators and symmetry-based classifications~\cite{Fu2007:PRB,Watanabe2018:SA}.

Finally, CPL-induced symmetry breaking is fundamentally distinct from that induced by linearly polarized light, strain, or proximity effects.
CPL alters the SSG structure itself, giving rise to new symmetry classes [Fig.~\ref{fig:FUM1}(d)].
In contrast, the latter perturbations generally reduce symmetry within the original SSG class without lifting the underlying spin-only symmetry constraints.
As long as these constraints remain intact, such perturbations cannot fundamentally alter the symmetry rules governing physical phenomena.
In particular, they cannot enable qualitatively new behaviors, such as the transition from even- to odd-parity spin splitting or the emergence of $\bm{n}_N$-odd $\bm{P}_e$, which reverses upon $\bm{n}_N$ reversal rather than remaining unchanged as in the corresponding equilibrium systems.

\vspace{1em}
\indent{$Acknowledgements$}---Computational resources were provided by the UB Center for Computational Research.

\bibliography{flmm}

\end{document}